\documentclass[11pt,letterpaper]{article}
\usepackage[T1]{fontenc}
\usepackage[margin=1in]{geometry}
\usepackage{amsmath,amsthm,newpxtext,newpxmath,microtype}
\usepackage[dvipsnames]{xcolor}
\usepackage{enumitem,tikz}
\usetikzlibrary{arrows.meta,decorations.pathreplacing}
\usepackage[colorlinks=true,linkcolor=blue,urlcolor=blue,citecolor=ForestGreen,
  pdfauthor={Laxman Dhulipala and Kishen N Gowda},
  pdftitle={Superconstant Recourse Lower Bounds for Dynamic Edge Orientation}]{hyperref}

\newtheorem{theorem}{Theorem}
\newtheorem{lemma}[theorem]{Lemma}
\newtheorem{corollary}[theorem]{Corollary}
\newtheorem*{claim}{Claim}
\newcommand{\ls}{\log^*}
\newcommand{\rev}{\operatorname{rev}}
\newcommand{\defn}[1]{\textbf{\emph{#1}}}

\setlist{leftmargin=1.65em,topsep=4pt,itemsep=3pt,parsep=0pt}
\makeatletter
\renewcommand{\paragraph}{\@startsection{paragraph}{4}{\z@}%
  {1.4ex \@plus 0.5ex \@minus 0.2ex}{-1em}{\normalfont\normalsize\bfseries}}
\makeatother
\definecolor{accent}{HTML}{005B72}
\definecolor{warm}{HTML}{9C3D1D}

\title{\vspace*{-1.5em} Superconstant Recourse Lower Bounds for \\
Dynamic Edge Orientation}
\author{%
  \begin{tabular}[t]{c}
    Laxman Dhulipala\\
    {\normalsize University of Maryland}\\
    {\normalsize\texttt{laxman@umd.edu}}
  \end{tabular}%
  \qquad\qquad
  \begin{tabular}[t]{c}
    Kishen N\ Gowda\\
    {\normalsize University of Maryland}\\
    {\normalsize\texttt{kishen19@umd.edu}}
  \end{tabular}%
}
\date{}

\begin{document}

\maketitle

\begin{abstract}
In 1999, Brodal and Fagerberg introduced the problem of maintaining an orientation of a fully dynamic $n$-vertex graph of arboricity at most $\alpha$ in which every vertex has $O(\alpha)$ outgoing edges. They asked whether $O(1)$ amortized edge flips per update could be achieved, and no superconstant lower bound was known for $O(\alpha)$ outdegree. In this paper, we give an elementary combinatorial proof that for every fixed integer $b\ge1$, maintaining maximum outdegree at most $b$ on a fully dynamic $n$-vertex forest requires $\Omega_b(2^{\log^* n})$ amortized flips per update, even offline. The lower bound extends to fractional orientations, randomized algorithms with expected outdegree bounds, growing outdegree bounds, and graphs of bounded arboricity.
\end{abstract}

\section{Introduction}

Dynamically maintaining an edge orientation with small maximum outdegree
is a fundamental primitive for dynamic sparse graphs. Starting from an empty simple graph
on $n$ vertices, each update inserts or deletes one edge, and every
intermediate graph is a union of at most $\alpha$ forests (arboricity at
most $\alpha$). After each update, every present edge must be directed
so that each vertex has outdegree at most a bound $b$. A \emph{flip}, or
one unit of recourse, reverses an edge present both before and after an
update.

Brodal and Fagerberg~\cite{BF} introduced the problem and proposed an elegant online algorithm. Using a potential argument, they established an
online-to-offline reduction showing that if an \emph{offline} sequence
of orientations (which knows all updates in advance) keeps outdegree at
most $b$ with $f$ amortized flips per update, then the online
algorithm has outdegree at most $3b$ with $O(1+f)$ amortized flips. They paired this reduction with an offline construction
achieving $O(\alpha)$ outdegree and $O(\log n)$ amortized flips per
update, and asked whether $O(1)$ amortized flips is achievable. 

Recent
work lowered the $O(\log n)$ bound rapidly through improved offline
constructions, as a breakthrough by Hiken and Wein~\cite{HW} achieved
$O(\alpha\log\log n)$ amortized flips and Dhulipala~\cite{D} improved
this to $O(\log\log n)$. For every fixed $k\ge2$, Domingues et
al.~\cite{DENS} obtained $O_k(\log^{(k)} n)$ amortized flips at
outdegree $O_k(\alpha)$, where $\log^{(k)}$ denotes $k$ successive
logarithms. On insertion-only forests, directing each tree of the final
forest toward a root gives zero flips offline at outdegree one, and
Bender et al.~\cite{BKKPS} achieved outdegree three and $O(1)$ amortized
flips online with high probability. On the lower-bound side, no
superconstant lower bound was known for maintaining $O(\alpha)$
outdegree, even for outdegree two on forests.

\paragraph{Our result.}
We answer Brodal and Fagerberg's question in the negative. Unlike the
insertion-only setting, maintaining outdegree at most $b$ on a fully
dynamic forest requires superconstant amortized flips for every fixed
$b\ge1$, even offline. We use binary logarithms and write $\ls n$ for
the number of logarithms needed to reach at most one.

\begin{theorem}\label{thm:forest}
For every fixed integer $b\ge1$ and all sufficiently large $n$, there is
an explicit sequence of $T=\Theta_b(n)$ updates on $n$ vertices for which
every intermediate graph is a forest and every sequence of orientations
of maximum outdegree at most $b$ incurs $\Omega_b(T\,2^{\ls n})$ flips.
The sequence starts and ends empty, and no edge is reinserted.
\end{theorem}

Theorem~\ref{thm:forest} applies even to offline algorithms, and
therefore to all online algorithms as well. In Appendix~\ref{sec:ext}, we extend the lower bound
to fractional orientations, randomized algorithms with expected
outdegree bounds, growing outdegree bounds, and graphs of bounded
arboricity $\alpha$.

\paragraph{Proof overview.}
To prove Theorem~\ref{thm:forest}, we build a $d$-regular
bipartite graph $H$ (for $d=2b+1$) together with an \emph{inspection
schedule}, a sequence of vertices of $H$ with repetitions. The schedule
implicitly defines an update sequence in which each right vertex has its
incident edges inserted just before its first appearance and deleted
just after its last, while keeping every snapshot a forest. Because $H$
has more than $b$ edges per vertex while every vertex has outdegree at
most $b$, each round of inspections forces a constant fraction of the
edges to flip. When the two endpoints of every edge alternate across
$m-1$ rounds, repeating this count forces $\Omega_b(m)$ amortized flips
per update (Section~\ref{sec:count}). Starting from $K_{d,d}$ ($m=1$),
we repeatedly double $m$ by combining the schedule with its reversal
while copying the graph and exchanging neighbors across copies to keep
every snapshot acyclic (Section~\ref{sec:double}). Each doubling step exponentiates the vertex count, so given $n$ vertices
we can double roughly $\ls n$ times, bringing both $m$ and the amortized
flip lower bound to $\Omega_b(2^{\ls n})$ (Section~\ref{sec:size}).

\section{Inspection schedules and flip lower bounds}\label{sec:count}

Fix an outdegree bound $b\ge1$, and consider a sequence of $T$ updates
on a vertex set $V$ of size $N$ with snapshots $G_0, G_1, \ldots, G_T$,
where $G_0$ is empty. An \defn{offline
orientation sequence} specifies an orientation of maximum outdegree at
most $b$ for each snapshot $G_t$ and can depend on all $T$ updates in
advance. In this section, we lower-bound the total number of flips $F$
incurred by any such offline sequence. Let $H=(V,E)$ denote the \defn{union
graph}, whose edge set $E$ consists of all edges present in at least
one snapshot $G_t$.

\paragraph{Counting at inspection times.}
Even when each snapshot $G_t$ is a forest and thus has at most $N-1$
edges, the union graph $H$ can contain more than $bN$ edges. Having
$|E|>bN$ alone does not force any flips, since inserting and immediately
deleting each edge in turn requires zero flips. To use these excess
edges to force flips, suppose each edge of $H$ is inserted once and each
vertex $v\in V$ is assigned an \defn{inspection time} when \emph{all}
its incident edges in $H$ are present.

The inspection times may differ across vertices, and
\defn{inspecting} $v$ at its assigned time \emph{counts} its outgoing
edges in the current orientation. Any edge that never flips in the
sequence keeps the same orientation throughout its lifetime and is
therefore counted when its tail is inspected. Equivalently, every edge
that is never counted must flip at least once. Since the $N$ inspections
count at most $bN$ outgoing edges in total, at least $|E|-bN$ edges are
never counted and therefore flip, giving $F\ge |E|-bN$. Because $T\ge |E|$, performing a single
inspection per vertex yields a lower bound $(|E|-bN)/T < 1$ on the amortized number of flips. To
achieve a superconstant lower bound, we need a way to repeat inspections
over the same edges.

\paragraph{Scheduling the inspections.}
Let $H$ be bipartite with left vertices $L$ and right vertices $R$. An
\defn{inspection schedule} $\sigma$ is a sequence of vertices of $H$
(with repetitions allowed) in which every right vertex $v\in R$ appears
at least once. Each occurrence of a vertex in $\sigma$ represents an
inspection of that vertex.

From $\sigma$, we obtain an update sequence as follows. For each
$v\in R$, we insert its incident edges one by one (in arbitrary order)
just before its first inspection and delete them one by one just after
its last. Between consecutive inspections, we complete all deletions
following the earlier inspection before starting any insertions
preceding the next. We call vertex $v$ \defn{live} from its first
inspection through its last, even if it appears only once. Inspecting a
left vertex causes no updates. Inspections between consecutive updates
see the same snapshot and orientation.

Because every edge in $H$ has exactly one endpoint in $R$, each edge is
inserted once and deleted once, yielding $T=2|E|$ updates starting and
ending with the empty graph. At any inspection, the
current snapshot consists of all edges incident to live right vertices.
Every intermediate snapshot is a subgraph of the snapshot at either the
preceding or the following inspection.

\paragraph{Repeating the count.}
Consider an edge $uv$ with $u\in L$ and $v\in R$. By our update rule,
$uv$ is automatically present at every inspection of $v$. It is also
present at every inspection of $u$ provided all occurrences of $u$ in
$\sigma$ fall between the first and last occurrences of $v$. To repeat the counting argument $m-1$ times without counting any flip on $uv$ twice, we require the inspections of $v$ and $u$ to alternate. For example, inspecting $v$ twice and then $u$ twice could allow one flip to make an edge uncounted at all four inspections. Alternation gives disjoint intervals in which to charge flips.
Restricting $\sigma$ to $\{u,v\}$ (keeping only $u$ and $v$) then gives
\begin{equation}\label{eq:alternation}
  \sigma|_{\{u,v\}}=(vu)^{m-1}v,
  \qquad\text{for example,}\qquad
  \underbrace{v\quad u}_{\text{round 1}}\qquad
  \underbrace{v\quad u}_{\text{round 2}}\qquad v
  \quad (m=3).
\end{equation}
For an integer $m\ge1$, we call $\sigma$ an \defn{$m$-alternating schedule}
if $\sigma|_{\{u,v\}}=(vu)^{m-1}v$ for every edge $uv\in E$ with $u\in L$ and
$v\in R$. The trailing $v$ keeps $uv$ present through all $m-1$ pairs $vu$.

\begin{lemma}\label{lem:cost}
Let $H=(V,E)$ be a $d$-regular bipartite graph on $N$ vertices with $|E|>0$, and let $\sigma$ be an $m$-alternating schedule for $H$, inducing $T = 2|E|$ updates. Every offline orientation sequence of maximum outdegree at most $b$ satisfies
\[
  F\ge(m-1)(|E|-bN)
  \qquad\text{and hence}\qquad
  \frac FT\ge \frac{m-1}{2}\left(1-\frac{2b}{d}\right).
\]
\end{lemma}

\begin{proof}
Since $|E|>0$ and $H$ is $d$-regular, every vertex has an incident edge,
so~\eqref{eq:alternation} ensures that every vertex in $L$ is inspected $m-1$
times and every vertex in $R$ is inspected $m$ times. For $1\le r<m$,
\defn{round $r$} consists of the $r$th inspection of each vertex. On each edge
$uv\in E$, these two inspections form the $r$th pair $vu$
in~\eqref{eq:alternation}, and $uv$ is present at both inspections. If neither
endpoint counts $uv$, then it is directed $u\to v$ when $v$ is inspected and
$v\to u$ when $u$ is inspected, so it must flip between them.

The $N$ inspections in round $r$ count at most $bN$ outgoing edges in total, so
at most $bN$ edges are counted by an endpoint and at least $|E|-bN$ edges flip
during their $r$th pairs. Although rounds may overlap in time, the $m-1$ pairs
on any single edge span disjoint intervals of updates, so no flip is counted
twice. Summing over all $m-1$ rounds gives $F\ge(m-1)(|E|-bN)$, and dividing by
$T=2|E|=dN$ yields the second inequality.
\end{proof}

\section{Doubling the number of inspections}\label{sec:double}

By Lemma~\ref{lem:cost}, setting $d=2b+1$ gives
\[
  \frac{F}{T}\ge\frac{m-1}{2d}.
\]
It therefore suffices to construct a $d$-regular bipartite
graph that admits an $m$-alternating schedule for large $m$ while
ensuring that every inspection sees a forest. We accomplish this by
repeatedly doubling $m$, starting from $K_{d,d}$. We first illustrate
the main idea on a small example and then present the general doubling
step.

\subsection{A warmup with two squares}\label{sec:example}

\begin{figure}[t]
\centering
\begin{tikzpicture}[x=1cm,y=1cm,
    edge/.style={line width=.85pt},
    oldswap/.style={edge,warm,densely dashed},
    newswap/.style={edge,accent,densely dashed},
    vertex/.style={fill=white,inner sep=1.5pt,font=\small},
    heading/.style={font=\small\bfseries}]
\foreach \dx/\dy/\panel/\labeltext in
  {0/3.4/0/{(a) Before the exchange},7.7/3.4/1/{(b) After the exchange},
   0/0/2/{(c) First interval},7.7/0/3/{(d) Second interval}}{
  \begin{scope}[shift={(\dx,\dy)}]
    \node[heading] at (2.9,2.54) {\labeltext};
    \coordinate (x0) at (.3,1.98);  \coordinate (a0) at (2.15,1.98);
    \coordinate (y1) at (3.65,1.98); \coordinate (b1) at (5.5,1.98);
    \coordinate (b0) at (.3,0);  \coordinate (y0) at (2.15,0);
    \coordinate (a1) at (3.65,0); \coordinate (x1) at (5.5,0);
    \draw[edge] (x0)--(a0) (x1)--(a1);
    \ifnum\panel=0
      \draw[oldswap] (a0)--(y0) (a1)--(y1);
    \else
      \draw[newswap] (a0)--(y1) (a1)--(y0);
    \fi
    \ifnum\panel=3\else \draw[edge] (x0)--(b0)--(y0);\fi
    \ifnum\panel=2\else \draw[edge] (y1)--(b1)--(x1);\fi
    \foreach \p/\lab in {x0/x_0,a0/A_0,y1/y_1,y0/y_0,a1/A_1,x1/x_1}
      \node[vertex] at (\p) {$\lab$};
    \ifnum\panel=2 \node[vertex,text=black!40] at (b1) {$B_1$};
    \else \node[vertex] at (b1) {$B_1$};\fi
    \ifnum\panel=3 \node[vertex,text=black!40] at (b0) {$B_0$};
    \else \node[vertex] at (b0) {$B_0$};\fi
  \end{scope}
}
\end{tikzpicture}
\caption{The union graph before and after the exchange (top), replacing the red dashed edges with the teal dashed edges.
In each interval of~\eqref{eq:warmup}, the present edges form a path and
leave one $B_i$ isolated (bottom), while every vertex has all of its
incident edges present whenever it is inspected.}
\label{fig:squares}
\end{figure}
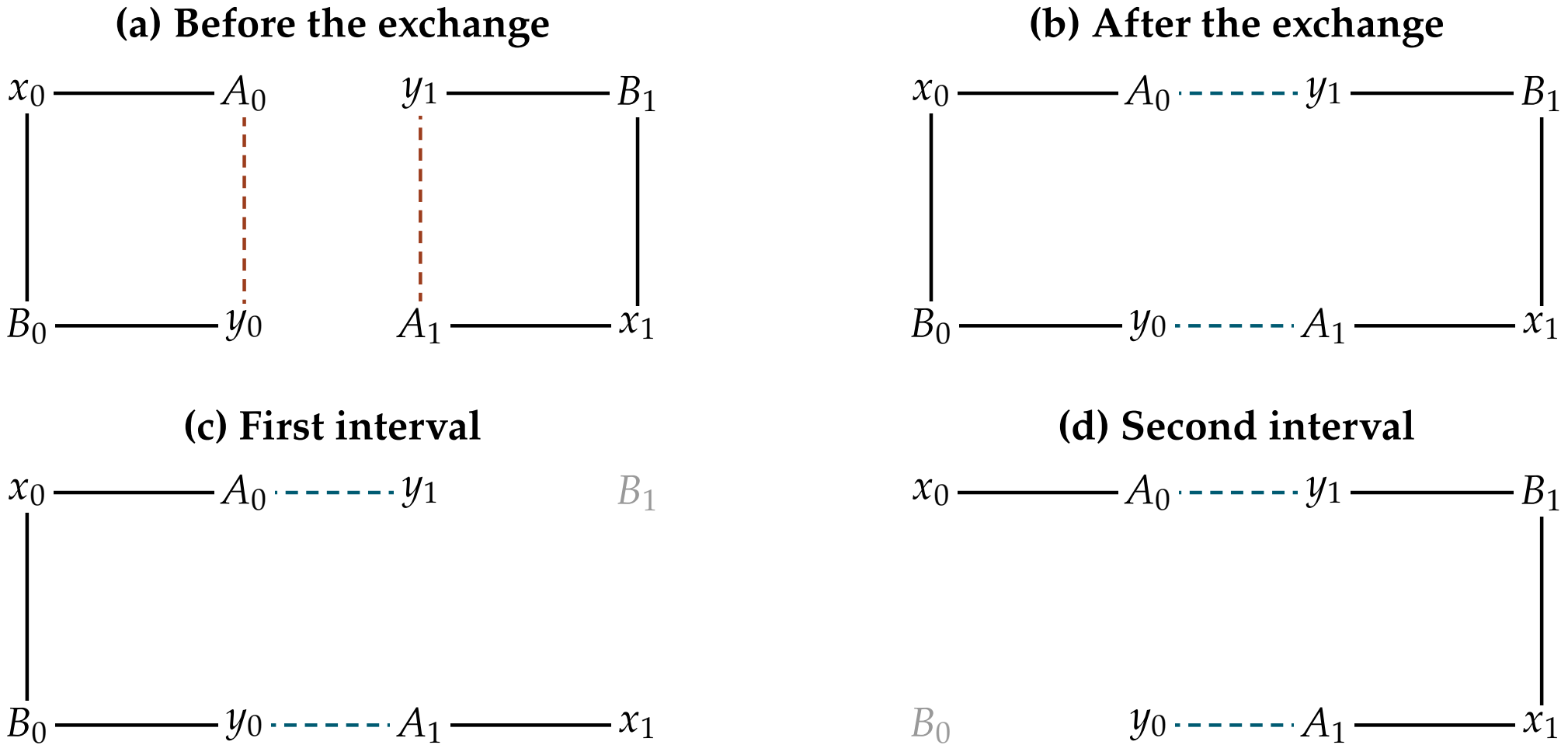

To illustrate how the construction avoids cycles, we start with the
smallest nontrivial degree, $d=2$. Although $d=2$ does not itself yield
a positive lower bound from Lemma~\ref{lem:cost} for any $b\ge1$, it
captures the exact mechanism used in the general case.

Consider the square $K_{2,2}$ with left vertices $x,y$ and right
vertices $A,B$. The schedule $AB$ is $1$-alternating, and its two
inspections see the star at $A$ followed by the star at $B$. To double
$m$ from $1$ to $2$, a natural attempt is
\[
                      A\quad B\quad x\quad y\quad B\quad A .
\]
This schedule is $2$-alternating, but the entire square is present at the inspection of $x$. In fact, \emph{every} $2$-alternating schedule for this square has the same problem. Both neighbors of $x$ must be live when we inspect $x$, and their two stars contain the entire square.

\paragraph{Separating two copies in time.}
We take two disjoint copies of the square, indexed by $0$ and $1$, and schedule $B_0$ and $B_1$ in disjoint time intervals while keeping both $A_0$ and $A_1$ live throughout. This gives the $2$-alternating schedule
\begin{equation}\label{eq:warmup}
  A_0\ A_1\quad
  \underbrace{B_0\ x_0\ y_0\ B_0}_{\text{first interval}}
  \quad
  \underbrace{B_1\ x_1\ y_1\ B_1}_{\text{second interval}}
  \quad A_1\ A_0 .
\end{equation}
So far, each copy still appears in full during its own interval (Figure~\ref{fig:squares}(a)), violating acyclicity.

\paragraph{Exchanging neighbors across copies.}
Keeping the schedule fixed, we replace the edges $A_0y_0$ and $A_1y_1$ with $A_0y_1$ and $A_1y_0$ (Figure~\ref{fig:squares}(b)). Because both $A_0$ and $A_1$ are inspected before and after \emph{both} intervals, we
are free to exchange their neighbors across copies without disturbing alternation. For instance, on $A_0y_1$ we still inspect $A_0$, then $y_1$, then $A_0$. The exchange joins the two squares into a single eight-cycle. Completing this cycle would require
$B_0$ and $B_1$ to be live simultaneously, which the schedule prevents, so every inspection sees a forest (Figure~\ref{fig:squares}(c)--(d)).

\paragraph{Building the schedule middle-out.}
To preview the general construction, we can also obtain~\eqref{eq:warmup} by starting with the left vertices $xy$ and processing the old schedule
$AB$ in reverse order (first $B$, then $A$). At $B$, we place $B$ on
both sides to form $BxyB$. At $A$,
we make two copies of the current graph and schedule (forming
$B_0x_0y_0B_0\,B_1x_1y_1B_1$), exchange the $y$-neighbors of $A_0$ and
$A_1$, and wrap with $A_0A_1$ in front and $A_1A_0$ at the back,
recovering~\eqref{eq:warmup}. 
This middle-out view turns the warmup into
a systematic procedure that generalizes to arbitrary degree $d$
and any $m$-alternating schedule. Here we could skip copying at $B$ because the star at $B$ was the only live star in $BxyB$. For uniformity, the general construction copies at every right vertex, including the first one encountered in the backward scan.

\subsection{The general construction}

We now generalize the warmup to arbitrary degree $d\ge2$ and arbitrary
$m$-alternating schedules, trading an increase in the number of vertices
for a doubling of $m$.

\begin{lemma}\label{lem:double}
Let $d\ge2$ and $m\ge1$ be integers. Given a $d$-regular bipartite graph
$H$ on $N>0$ vertices with an $m$-alternating schedule $\sigma$, we can
explicitly construct a $d$-regular bipartite graph $H'$ on $N d^{N/2}$
vertices with a $2m$-alternating schedule $\sigma'$. If every inspection
in $\sigma$ sees a forest, so does every inspection in $\sigma'$.
\end{lemma}

\paragraph{A first attempt.}
On any edge $uv$ ($u\in L$, $v\in R$), the alternating pattern
$P=(vu)^{m-1}v$ is a palindrome that starts and ends with $v$, so
concatenating $\sigma$ with its reversal $\rev(\sigma)$ would produce
two consecutive inspections of $v$ in the restricted schedule. To repair
alternation on every edge simultaneously, let $U$ list all left vertices
once each and consider the schedule $\sigma\,U\,\rev(\sigma)$.
Restricting to $\{u,v\}$ inserts a single $u$ between $P$ and
$\rev(P)=P$, giving $P\,u\,\rev(P)=(vu)^{2m-1}v$, so the schedule is
$2m$-alternating. However, every right vertex appears in both $\sigma$
and $\rev(\sigma)$ and is therefore live throughout $U$, causing all of
$H$ to appear at once. Since $H$ is $d$-regular with $d\ge2$, it has at
least $N$ edges and therefore contains a cycle.

\paragraph{Building middle-out.}
To avoid cycles, we build the schedule middle-out while copying the
graph and exchanging neighbors as in the warmup. On every edge $uv$
($u\in L$, $v\in R$), the alternating pattern~\eqref{eq:alternation}
ends with $v$, so the last occurrence of $v$ in $\sigma$ comes after
every occurrence of its neighbors. Consequently, when we scan $\sigma$
backward starting from $S=U$ and first reach $v\in R$, we have
encountered none of its neighbors in the scan. Each current copy of a
neighbor appears exactly once in the partial schedule $S$ (inherited from
$U$), and no copy of $v$ has yet appeared. Making $d$ copies of $S$ and
wrapping with copies of $v$ on both ends therefore lets us exchange
$v$'s neighbors across copies without disturbing alternation, just as at
$A$ in Figure~\ref{fig:squares}.

\paragraph{The construction.}
We scan the original schedule $\sigma$ backward, maintaining a current
graph $J$ and a partial schedule $S$ on its vertices. Initially, $J=H$
and $S=U$. Each vertex of $H$ carries its own name as a label. Each
copy of a vertex is a distinct vertex that inherits its label and side
of the bipartition.
At each occurrence of a vertex $w$ in the scan, perform the following steps.
\begin{enumerate}
\item If $w$ is a right vertex seen for the first time in the scan,
copy at $w$ as described below.
\item In all cases, let $D$ be the list of all vertices of $J$ labeled $w$, with each appearing
once, in any order. Replace $S$ by $D\,S\,\rev(D)$.
\end{enumerate}
When the scan ends, set $H'=J$ and $\sigma'=S$. Roughly speaking,
step~1 preserves acyclicity by copying and exchanging neighbors, while
step~2 builds $2m$-alternation by wrapping the schedule.

\paragraph{Copying at $v$.} We make $d$ disjoint copies of the entire current
graph $J$, called \defn{blocks} $0,\ldots,d-1$, and for each block $j$ we
form $S_j$ by replacing every vertex in $S$ with its copy in block $j$.
We then exchange neighbors \emph{only at right vertices labeled $v$},
leaving every edge whose right endpoint has any other label unchanged
within its block. For each vertex $z$ of $J$ labeled $v$, each copy of
$z$ initially has all $d$ of its neighbors in its own block, and we
redistribute them across the $d$ blocks, \emph{one per block}, while
preserving every vertex's degree.

Concretely, for each right vertex $z$ labeled $v$, we fix an arbitrary
ordering $a_0,\ldots,a_{d-1}$ of the neighbors of $z$ (used for all $d$
copies of $z$) and write $x^j$ for the copy of $x$ in block $j$, with
block indices taken modulo $d$. Using a cyclic shift, we keep the edge
from $z^j$ to $a_0^j$ in block $j$, connect $z^j$ to $a_1^{j+1}$ in the
next block, and so on. That is, we replace each edge $z^j a_i^j$ by
\[
              z^j a_i^{\,(j+i)\bmod d}\qquad(0\le i,j<d).
\]
For $d=2$ with $a_0=x$ and $a_1=y$, this reproduces the exchange at $A$
in Figure~\ref{fig:squares}, exchanging the $y$-neighbors of $A_0$ and
$A_1$ while leaving all edges at $B_0$ and $B_1$ unchanged. Finally, we
update $J$ to the resulting graph and replace $S$ by $S_0 S_1\cdots S_{d-1}$.

\paragraph{Analysis.}
We verify that $(H',\sigma')$ satisfies all properties required by
Lemma~\ref{lem:double} through three claims.

\begin{claim}[Structure and size]
Throughout the construction, the current graph $J$ maintains the
\defn{neighbor-label invariant}, meaning that at every vertex labeled
$x$, the labels of its neighbors are precisely the neighbors of $x$ in
$H$, each once. After each copying step at a right vertex $v$, the $d$
neighbors of every copy $z^j$ of a vertex $z$ labeled $v$ lie in
distinct blocks. In particular, $H'$ is simple, bipartite, and
$d$-regular, and has $N d^{N/2}$ vertices.
\end{claim}

\begin{proof}
The neighbor-label invariant holds initially for $J=H$. Suppose it holds
just before copying at $v\in R$. Then every vertex $z$ labeled $v$ has
degree $d$, and distinct vertices labeled $v$ have disjoint neighborhoods
in $J$ (since no left vertex has two neighbors labeled $v$), so their
cyclic shifts do not interfere.

Fix a vertex $z$ labeled $v$. For fixed $j$, as $i$ varies,
$(j+i)\bmod d$ runs through all $d$ blocks, so $z^j$ keeps one copy of
each neighbor $a_i$, in \emph{distinct blocks}. Conversely, for fixed
$i$, as $j$ varies, $(j+i)\bmod d$ again runs through all $d$ blocks, so
each copy of $a_i$ receives exactly one copy of $z$ as a neighbor. Edges
with other right labels stay inside their blocks, so the invariant holds
at both ends of every edge. In particular, $J$ stays simple, bipartite,
and $d$-regular throughout.

Finally, since $H$ is $d$-regular and bipartite, we have $|R|=N/2$. Each
of these $N/2$ right vertices triggers one copying step that multiplies
the vertex count by $d$, giving $N d^{N/2}$ vertices in $H'$.
\end{proof}

\begin{claim}[Alternation]
The final schedule $\sigma'$ is $2m$-alternating for $H'$.
\end{claim}
\begin{proof}
    Fix an edge $uv$ of $H$ with $u\in L$ and $v\in R$. Let $Q$ be the suffix of $\sigma$ processed so far, restricted to $\{u, v\}$ and read in its original order. We maintain the invariant that for every current edge with endpoint labels $u$ and $v$, restricting $S$ to its endpoints and reading their labels gives $Qu\rev(Q)$. Initially $Q$ is empty, and $S=U$ contains each left vertex once and no right vertices, so the invariant holds.

    Copying an edge within a block preserves its restricted schedule, since inspections in other blocks disappear upon restriction. The only copying step that can change the endpoints of an edge labeled $u,v$ is the step at $v$. At that point $Q$ is empty, because copying occurs at the last occurrence of $v$ in $\sigma$, before the backward scan sees any other occurrence of $u$ or $v$. Each copy of $u$ appears once in the concatenated schedule and no copy of $v$ appears, so the invariant also holds for the new edges.

    When the scan processes an occurrence of $u$ or $v$, it prepends that label to $Q$, and step 2 places the label at both ends of the restricted schedule, preserving $Qu\rev(Q)$. Other labels affect neither side of the invariant. At the end, $Q = (vu)^{m-1}v$, so the restriction to each edge of $H'$ is $Qu\rev(Q) = (vu)^{2m-1}v$, as required.
\end{proof}

\begin{figure}[t]
\centering
\begin{tikzpicture}[x=1cm,y=1cm,
    aedge/.style={line width=.9pt,accent},
    bedge/.style={line width=.9pt,warm},
    missing/.style={line width=.9pt,warm,dash pattern=on 3.2pt off 2.2pt},
    vertex/.style={fill=white,inner sep=2pt,font=\small},
    bvertex/.style={fill=accent!6,inner sep=2pt,font=\small},
    cut/.style={vertex,text=accent},
    done/.style={vertex,text=warm},
    bdone/.style={bvertex,text=warm},
    tag/.style={font=\scriptsize,text=black!55},
    heading/.style={font=\small\bfseries}]
  \node[heading] at (3.50,1.52) {(a) Segments in different blocks};
  \foreach \h/\i in {.68/0,-.68/1}{
    \fill[accent!6,rounded corners=3pt] (1.34,\h-.34) rectangle (5.66,\h+.34);
    \node[font=\scriptsize,text=accent,anchor=east] at (1.22,1.24*\h) {$S_{\i}$};
  }
  \coordinate (a0) at (.20,0);
  \coordinate (a1) at (6.80,0);
  \foreach \h/\i in {.68/0,-.68/1}{
    \coordinate (l\i) at (2.06,\h);
    \coordinate (m\i) at (3.50,\h);
    \coordinate (r\i) at (4.94,\h);
    \draw[aedge] (a0) -- (l\i) (r\i) -- (a1);
    \draw[bedge] (l\i) -- (m\i) -- (r\i);
  }
  \node[cut] at (a0) {$A_0$};
  \node[cut] at (a1) {$A_1$};
  \foreach \i/\a/\b in {0/x/y,1/y/x}{
    \node[bvertex] at (l\i) {$\a_{\i}$};
    \node[bdone] at (m\i) {$B_{\i}$};
    \node[bvertex] at (r\i) {$\b_{\i}$};
  }

  \node[font=\footnotesize,text=black!75,anchor=east] at (.44,-1.74) {$S$:};
  \node[font=\footnotesize,text=accent] at (.96,-1.74) {$A_0\ A_1$};
  \fill[accent!6,rounded corners=2.5pt] (1.54,-1.96) rectangle (3.36,-1.52);
  \node[font=\footnotesize] at (2.45,-1.74)
    {$\textcolor{warm}{B_0}\ x_0\ y_0\ \textcolor{warm}{B_0}$};
  \draw[accent!80,line width=.65pt,decorate,decoration={brace,mirror,amplitude=3.2pt}]
    (1.56,-2.02) -- (3.34,-2.02)
    node[midway,below=4pt,font=\scriptsize,text=accent] {$S_0$};
  \fill[accent!6,rounded corners=2.5pt] (3.70,-1.96) rectangle (5.52,-1.52);
  \node[font=\footnotesize] at (4.61,-1.74)
    {$\textcolor{warm}{B_1}\ x_1\ y_1\ \textcolor{warm}{B_1}$};
  \draw[accent!80,line width=.65pt,decorate,decoration={brace,mirror,amplitude=3.2pt}]
    (3.72,-2.02) -- (5.50,-2.02)
    node[midway,below=4pt,font=\scriptsize,text=accent] {$S_1$};
  \node[font=\footnotesize,text=accent] at (6.08,-1.74) {$A_1\ A_0$};

  \draw[-{Stealth[length=4.5pt]},accent,line width=.8pt] (5.84,.70) to[bend left=11]
    node[midway,above=2pt,font=\scriptsize,text=black!65] {$S_0$ labels} (10.12,.46);

  \node[heading] at (12.15,1.52) {(b) Labels of $S_0$ segment in $H$};
  \coordinate (A) at (10.65,-.06);
  \coordinate (B) at (13.65,-.06);
  \coordinate (x) at (12.15,.66);
  \coordinate (y) at (12.15,-.78);
  \draw[aedge] (x) -- (A) -- (y);
  \draw[missing] (x) -- (B) -- (y);
  \node[cut] at (A) {$A$};
  \node[tag,anchor=north] at (10.62,-.30) {$(A_0,A_1)$};
  \node[done] at (B) {$B$};
  \node[tag,anchor=west] at (13.86,-.06) {$(B_0)$};
  \node[vertex] at (x) {$x$};
  \node[tag,anchor=south] at (12.15,.85) {$(x_0)$};
  \node[vertex] at (y) {$y$};
  \node[tag,anchor=north] at (12.15,-.97) {$(y_0)$};
  \node[font=\scriptsize,text=warm,anchor=west] at (13.06,.42) {absent at $t$};

  \node[font=\footnotesize,text=black!75,anchor=east] at (11.14,-1.74) {$\sigma$:};
  \node[font=\footnotesize,text=accent] at (11.50,-1.74) {$A$};
  \draw[accent!80,line width=.65pt,-{Stealth[length=3pt]}] (11.50,-2.15) -- (11.50,-1.96);
  \node[font=\scriptsize,text=accent,anchor=north] at (11.50,-2.16) {time $t$};
  \fill[warm!8,rounded corners=2.5pt] (12.38,-1.96) rectangle (12.94,-1.52);
  \node[font=\footnotesize,text=warm] at (12.66,-1.74) {$B$};
  \draw[warm!80,line width=.65pt,-{Stealth[length=3pt]}] (12.66,-2.15) -- (12.66,-1.96);
  \node[font=\scriptsize,text=warm,anchor=north,align=center] at (12.66,-2.16)
    {after $t$\\[-1.5pt](finished)};
\end{tikzpicture}
\caption{The acyclicity proof on the warmup. (a)~Cutting the
eight-cycle at $A_0$ and $A_1$ gives one segment per block, with $S_0$ and
$S_1$ occupying disjoint intervals of $S$ (bottom). (b)~The labels of the
$S_0$ segment recover the square in $H$. In
$\sigma=AB$ (bottom), $A$ is inspected at $t$ while $B$ occurs after $t$, so
$B$ is not live at $t$ (both dashed edges absent) and already finished.
Symmetrically, $B_0$ and $B_1$ have disjoint live intervals inside $S_0$ and
$S_1$.}
\label{fig:cycle-segments}
\end{figure}
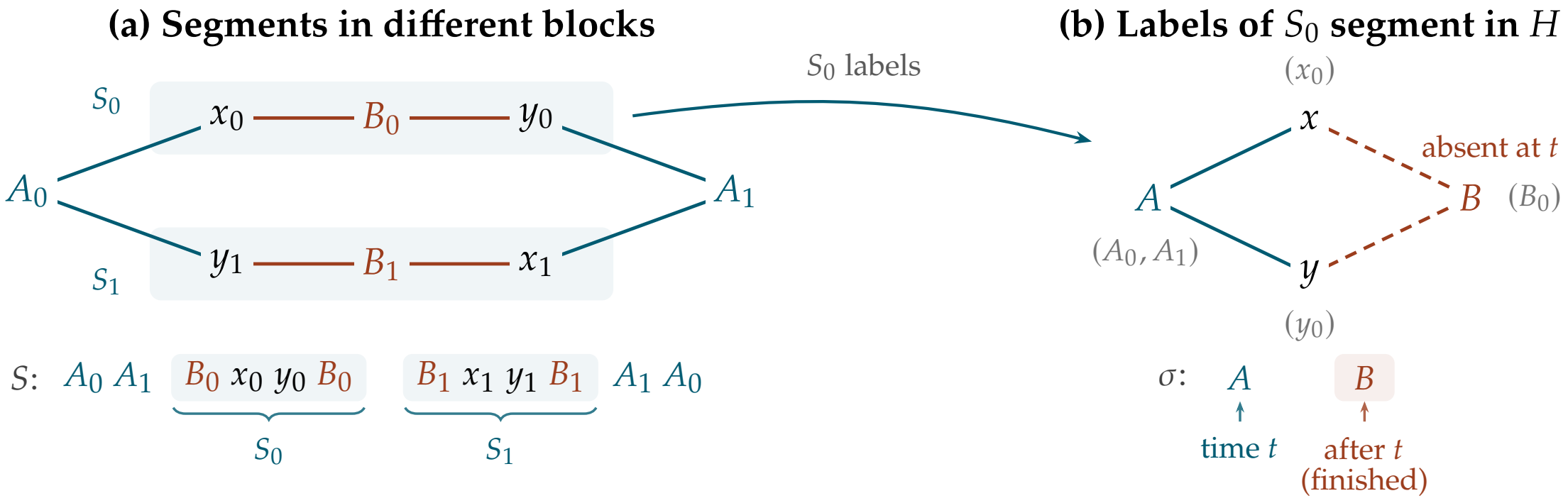

\begin{claim}[Acyclicity]
If every inspection in $\sigma$ sees a forest, then every inspection in
$\sigma'$ sees a forest.
\end{claim}

\begin{proof}
In the warmup (Figure~\ref{fig:squares}), the eight-cycle never
appeared in full because $B_0$ and $B_1$ had disjoint live intervals. We
show that every simple cycle in $H'$ contains two
right vertices with disjoint live intervals in $\sigma'$.
Call a right label \defn{seen} once the backward scan has
processed at least one occurrence in $\sigma$, and \defn{finished} once it
has processed all of them.

We maintain the invariant that every simple cycle in $J$ whose
right labels have all been seen contains two right vertices with
finished labels and disjoint live intervals in $S$. Initially, no
right labels have been seen, so the invariant holds vacuously.
At the end of the scan, every right label has been seen, so every
simple cycle in $H'$ contains two right vertices that are never live
simultaneously, proving the claim.

\emph{A step without copying.}
Such a step introduces no new seen right label and cannot extend the live
interval of any finished vertex, so every cycle whose right labels have
all been seen keeps its disjoint finished pair.

\emph{Copying at $v$.}
Suppose the scan encounters a right label $v$ for the first
time, at position $t$ of $\sigma$, and copies at $v$. Consider
a simple cycle in the new graph whose right labels have now all
been seen. Because only edges incident to vertices labeled $v$
cross between blocks, any such cycle that avoids $v$ stays inside a single
block and inherits its finished pair by induction.

Otherwise, the cycle contains some vertex labeled $v$. Its two
neighbors on the cycle lie in different blocks, so the remainder of the
cycle must visit at least one other vertex labeled $v$ to reconnect them.
Cutting the cycle at all vertices labeled $v$ therefore splits it into at
least two segments, each running between two vertices labeled $v$ with its
interior in a single block, and with the interiors of consecutive segments
in different blocks (Figure~\ref{fig:cycle-segments}(a)). We show that
each segment contains an internal right vertex with a finished label.

\emph{Finding a finished label.}
Fix a segment and replace its vertices by their labels, identifying
equal labels and keeping each edge once. By the neighbor-label
invariant, this gives a connected subgraph of $H$. Every label other than
$v$ occurs at an internal vertex of the segment, whose two cycle
neighbors have distinct labels, so every vertex of this subgraph other
than $v$ has degree at least two. Since every tree with at least one edge
has at least two leaves, this subgraph contains a cycle
(Figure~\ref{fig:cycle-segments}(b)). The snapshot of $\sigma$ at $t$ is
a forest, so it omits some edge of this subgraph. Let $w$ be its right
endpoint. Since live right vertices have all incident edges present, $w$
is not live at $t$. In particular, $w\ne v$, so the segment contains an
internal vertex labeled $w$. Because all right labels on the cycle have
been seen, $w$ occurs in the scanned suffix after $t$. It cannot also
occur before $t$ without being live at $t$, so all occurrences of $w$ lie
after $t$ and $w$ is finished.

Finally, choose an internal finished right vertex from each of
two consecutive segments. Their interiors lie in different blocks, say
$i$ and $j$. Because their labels are finished, all
their occurrences lie in the disjoint block schedules $S_i$ and
$S_j$, so their live intervals are disjoint, establishing the
invariant.
\end{proof}

Together, these three claims prove Lemma~\ref{lem:double}.

\section{Counting vertices}\label{sec:size}

Each application of Lemma~\ref{lem:double} doubles the alternation
parameter $m$ while exponentiating the graph size. Within $n$ vertices
we can therefore double roughly $\ls n$ times, yielding
$m=\Omega_b(2^{\ls n})$.

\begin{proof}[Proof of Theorem~\ref{thm:forest}]
Set $d=2b+1\ge3$. We start from $H=K_{d,d}$ ($N_0=2d$ vertices) with the
$1$-alternating schedule listing each right vertex once, so every
inspection sees a star (a forest). Applying Lemma~\ref{lem:double} $i$
times yields a $d$-regular bipartite graph on $N_i$ vertices with
$T_i=dN_i$ updates and a $2^i$-alternating schedule in which every
inspection sees a forest.

By Lemma~\ref{lem:double}, $N_{i+1}=N_i d^{N_i/2}$ and hence
$T_{i+1}=T_i\,d^{N_i/2}$. Because $T_i\ge T_0=2d^2\ge18$, we have
$T_i\le 2^{T_i/2}$, and because $d\le 2^d$, we have
$d^{N_i/2}\le 2^{dN_i/2}=2^{T_i/2}$. Multiplying these bounds yields
\[
  T_{i+1}\le 2^{T_i/2}\cdot 2^{T_i/2}=2^{T_i},
\]
and therefore $\ls T_{i+1}\le 1+\ls T_i$. Setting $h=\ls T_0=\ls(2d^2)$,
we obtain $\ls T_i\le h+i$ for all $i\ge0$ by induction.

Take $k=\ls n-h-1$ (so $k\ge1$ for $n$ sufficiently large). Then
$\ls T_k\le h+k<\ls n$, which implies $N_k<T_k<n$. By
Lemma~\ref{lem:cost}, every offline orientation sequence of maximum
outdegree at most $b$ satisfies
$F/T_k\ge(2^k-1)/(2d)=\Omega_b(2^{\ls n})$, since both $d$ and $h$
depend only on $b$. We run this sequence on $\lfloor n/N_k\rfloor$
vertex-disjoint copies in succession, leaving unused vertices isolated.
These copies cover more than $n/2$ vertices, giving
$T=\lfloor n/N_k\rfloor T_k=\Theta_b(n)$ updates while preserving the
same amortized lower bound $F/T=\Omega_b(2^{\ls n})$. Every intermediate
graph is a forest, the sequence starts and ends empty, and no edge is
reinserted.
\end{proof}

\section{Conclusion}\label{sec:conclusion}

We proved that maintaining maximum outdegree at most $b$ on a fully
dynamic $n$-vertex forest requires $\Omega_b(2^{\ls n})$ amortized flips
per update for every fixed $b\ge1$, even offline, resolving the question
of Brodal and Fagerberg~\cite{BF} in the negative.
The next obvious direction is to close the gap between the upper and
lower bounds for this problem in the worst-case and amortized settings.
Obtaining a better understanding of the adaptive arboricity setting
(where the outdegree bound adapts to the current arboricity over time)
would also be of great interest.

\appendix
\section{Extensions}\label{sec:ext}

We extend Theorem~\ref{thm:forest} to fractional orientations,
randomized algorithms, growing outdegree bounds, and bounded-arboricity graphs, and close with a brief remark on earlier lower bounds.

\paragraph{Fractional orientations.}
A \defn{fractional orientation} splits one unit per edge into
nonnegative shares at its endpoints, and the sum received at a vertex is
its \defn{load}. On each update, a surviving edge incurs recourse equal
to the absolute change in its share at either endpoint, and $F$ denotes
the total recourse over all edges and updates. Giving the tail the whole
unit recovers ordinary orientations, with load equal to outdegree and
$F$ equal to the number of flips.

Lemma~\ref{lem:cost} holds for fractional orientations with any real
load bound $b\ge0$, without requiring the snapshots to be forests.
For the $r$th pair $vu$ on an edge $uv$, let $x$ and $y$ be the shares
at $v$ at the two inspections, respectively. The edge contributes $x$ to
the load inspected at $v$ and $1-y$ to the load inspected at $u$, so
\[
  x+(1-y)+|x-y|\ge1.
\]
By the triangle inequality, $|x-y|$ is at most the recourse on $uv$
between the two inspections. Summing over all $m-1$ rounds and all edges
gives $(m-1)|E|\le b(m-1)N+F$ as before, proving the fractional version
of Theorem~\ref{thm:forest} on the same update sequence.

\paragraph{Randomized algorithms.}
Suppose the load bound holds only in expectation at each vertex and
time. On our fixed update sequence, replacing every share by its
expectation yields a deterministic fractional orientation satisfying the
same load bound. For any change $\Delta$ in an edge's share,
$|\mathbb E[\Delta]|\le\mathbb E[|\Delta|]$, so by linearity of
expectation the fractional lower bound also holds for the expected
recourse.

\paragraph{Growing outdegree and bounded arboricity.}
We choose a larger degree $d=\lceil4b\rceil$ so that the factor
$1-2b/d$ in Lemma~\ref{lem:cost} stays at least $1/2$ as $b$ grows.
For fixed $b$ and $\alpha$, the condition below simply requires $n$
to be sufficiently large.

\begin{corollary}\label{cor:arb}
Let $n,\alpha\ge1$ be integers and $b\ge1$ be real. If
$g=\ls(n/\alpha)-\ls b\ge6$, there is an explicit sequence of
$T=\Theta(\alpha b n)$ updates on $n$ vertices such that every intermediate
graph has arboricity at most $\alpha$ and every sequence of fractional
orientations of load at most $\alpha b$ satisfies $F/T\ge2^{g-8}$.
The sequence starts and ends empty with no reinsertions. Its union graph
is bipartite of maximum degree $\alpha\lceil4b\rceil$.
\end{corollary}

\begin{proof}
Following Section~\ref{sec:size} with $d=\lceil4b\rceil$, we apply
Lemma~\ref{lem:double} $k=g-5\ge1$ times to obtain a $d$-regular
bipartite graph on $N_k$ vertices with $T_k=dN_k$ updates and a
$2^k$-alternating schedule. To check that $\alpha N_k<n$, we bound
$h=\ls(2d^2)$.
For $b\le16$, we have $2d^2\le2\cdot64^2<2^{16}$, so $h\le4$.
For $b>16$, we have $d<8b$ and $\log(2d^2)<7+2\log b\le b$,
so $h\le1+\ls b$. In both cases $h\le\ls b+4$. As in
Section~\ref{sec:size}, $\ls T_k\le h+k<\ls(n/\alpha)$, so
$N_k<T_k<n/\alpha$ and $\alpha N_k<n$.

We replace each vertex by $\alpha$ copies and each edge by all $\alpha^2$
edges between its endpoints' copies. In the schedule, we replace each
inspection of a vertex by a list of its copies, each inspected once.
For any new edge, restricting the schedule to its endpoints keeps exactly
one inspection from each list for either endpoint. Thus the schedule
remains $2^k$-alternating.

During a list, a copy of a right vertex can be live only if the original
was live at the corresponding old position. Thus the current graph is
a subgraph of the old forest with each edge replaced by $K_{\alpha,\alpha}$.
In this full expansion, number the copies modulo $\alpha$. For fixed $j$,
the edges from left copy $i$ to right copy $(i+j)\bmod\alpha$ form
$\alpha$ disjoint copies of the old forest as $i$ varies. The $\alpha$
choices of $j$ partition the full expansion into $\alpha$ forests, and
restricting this partition to each snapshot (and hence each intermediate
graph) proves the arboricity bound.

The resulting union graph is $\alpha d$-regular. Because $d\ge4b$, we
have $1-2(\alpha b)/(\alpha d)\ge1/2$, so Lemma~\ref{lem:cost} with load
bound $\alpha b$ gives amortized recourse at least
$(2^k-1)/4\ge2^{k-3}=2^{g-8}$ per update. As in Section~\ref{sec:size},
we run the sequence on $\lfloor n/(\alpha N_k)\rfloor$ vertex-disjoint
copies covering more than $n/2$ vertices to obtain
$T=\Theta(\alpha d n)=\Theta(\alpha b n)$ with the same lower bound
$F/T\ge2^{g-8}$.
\end{proof}

\paragraph{Earlier lower bounds at tight outdegree.}
Earlier $\Omega(n)$ amortized flip lower bounds rely on snapshots with
tight edge counts. If an $n$-vertex graph has $bn-c$ edges at outdegree
bound $b$, at most $c$ vertices can have outdegree below $b$. Sequences
built from graphs with $c=O(1)$ force $\Omega(n)$ amortized flips for
outdegree $\alpha$ at fixed arboricity $\alpha$~\cite{BF}, three on
planar graphs~\cite{CHRT}, and two on outerplanar graphs~\cite{DNS}. Once the
outdegree bound exceeds $\alpha$, however, every snapshot can have
global slack (for example, on a forest at outdegree $b\ge2$, fewer than
half the vertices can reach outdegree $b$ at once), and this static
count breaks down.

\section*{AI methodology}

An initial proof of our lower bound was obtained during interactions with Astra~6.2 while trying to obtain improved upper bounds for the problem. The
original proof was probabilistic and considerably more complicated,
adapting the randomized list-doubling method of Cohen et
al.~\cite[\S4.3 of the full version]{CLNSS} to sample a random bipartite
graph and using a spectral trace bound and cycle deletion to ensure
every snapshot is a forest. The authors then worked interactively with
Astra~6.3 and Gemini~4 Neon (Google) to significantly
simplify the argument, obtain a deterministic construction, and recast
the proof in terms of inspection schedules, cyclic neighbor exchanges
across copies of the graph, and an elementary inductive acyclicity
proof. The authors guided the models by proposing directions and
reviewing their intermediate steps, and also used them to check small
instances, review the literature, revise and simplify the exposition,
and draw the figures. The authors remain responsible for all
mathematical content in the paper.

\bibliographystyle{plain}
\bibliography{references}
\end{document}